\documentclass[sigconf,nonacm,balance=false]{acmart}
\usepackage{tikz}
\usetikzlibrary{arrows.meta}
\usepackage{algorithm}
\usepackage{algpseudocode}
\graphicspath{{figures/}}
\ifdefined\pdfsuppressptexinfo
\fi
\setcopyright{none}
\hypersetup{keeppdfinfo}
\newcommand{\reportcontactmark}{\texorpdfstring{\textsuperscript{\textdagger}}{}}
\newcommand{\reportcorresponding}{\texorpdfstring{\textsuperscript{*}}{}}
\newcommand{\reportemail}[1]{\href{mailto:#1}{\nolinkurl{#1}}}
\makeatletter
\renewcommand{\@mkauthors@iii}{%
  \global\setbox\mktitle@bx=\vbox{%
    \unvbox\mktitle@bx
    \centering
    {\large\def\and{,\penalty0\hskip.6em}\authors\par}%
    \smallskip
    {\small\reportcontacts\par}%
    \medskip}}
\makeatother

\begin{document}
\title{HyperInfraRSI: Evidence-Guided Optimization of Distributed~Model~Training}
\author{Weicheng~Xue\reportcontactmark}
\author{Xiansong~Huang}
\author{Renjie~Lv}
\author{Xizheng~Pang}
\author{Xiangyi~Li}
\author{Luobin~Liu}
\author{Xuetong~Zhang}
\author{Gangqiang~Han}
\author{Yanwei~Liu}
\author{Chongming~Liu}
\author{Li~Yuan}
\author{Huihui~Zhou\reportcorresponding}
\author{Teng~Su\reportcorresponding}
\author{Yonghong~Tian\reportcorresponding}
\renewcommand{\shortauthors}{Xue et al.}
\authorsaddresses{}
\newcommand{\reportcontacts}{%
  \reportcontactmark\,\reportemail{xuewch@pcl.ac.cn}\par
  \textsuperscript{*}Corresponding authors\enspace
  H. Zhou (\reportemail{zhouhh@pcl.ac.cn})\quad
  T. Su (\reportemail{suteng@huawei.com})\quad
  Y. Tian (\reportemail{tianyh@pcl.ac.cn})}

\begin{abstract}
HyperInfraRSI is an agent-driven performance optimization system for
distributed model training. A planning agent uses traces from the
HyperParallel training framework to propose changes to code or configuration.
A trial controller checks numerical behavior, verifies which implementation
ran and times complete optimizer updates without profiling. At fixed work,
each confirmed gain establishes the reference for the next trial. Across
workloads, recursive self-improvement (RSI) revises the procedures and
executable checks that guide subsequent trials.
On Qwen3.5-9B, successive changes to gated delta-rule kernels, activation
checkpointing and normalization raised model FLOPs utilization (MFU) from
6.41\% to 36.44\% at fixed work on eight dies, a $5.69\times$ throughput gain.
In an archived 256-die campaign, the full 763B DeepSeek V4.1 Flash model
started at 3.50\% MFU with all auxiliary prediction anchors. Sampling 1,024
anchors per sequence established a new workload. Its first screen measured
11.11\% MFU (updates 4--8). On matched windows (updates 9--30), an
independently developed configuration raised MFU from 22.62\% to 26.36\%,
crossing the campaign's 25\% target with 16.55\% higher supervised throughput
per die. On Qwen2.5-VL-3B, host timing exposed a stalled
input pipeline, and repairing its prefetch path increased supervised
throughput by 8.04\% at fixed work. Comparing two repository versions also
showed what transferred across tasks. A fixed suite of model bring-up checks
went from 2 of 8 to 8 of 8 correct verdicts.
\end{abstract}

\maketitle

\section{Introduction}
\label{sec:introduction}

During training of Qwen2.5-VL-3B, the input iterator stalled for a median of
313~ms even though background prefetch was enabled in the configuration.
The vision-language entry point bypassed the prefetcher. Connecting it to
the training loop reduced the median wait to below 1~ms in a diagnostic
run. In independent, unprofiled timings the repaired path delivered
8.04\% more supervised tokens per second at the same workload
(Table~\ref{tab:fixed-pairs}, Appendix~\ref{app:vlm-sequence}).

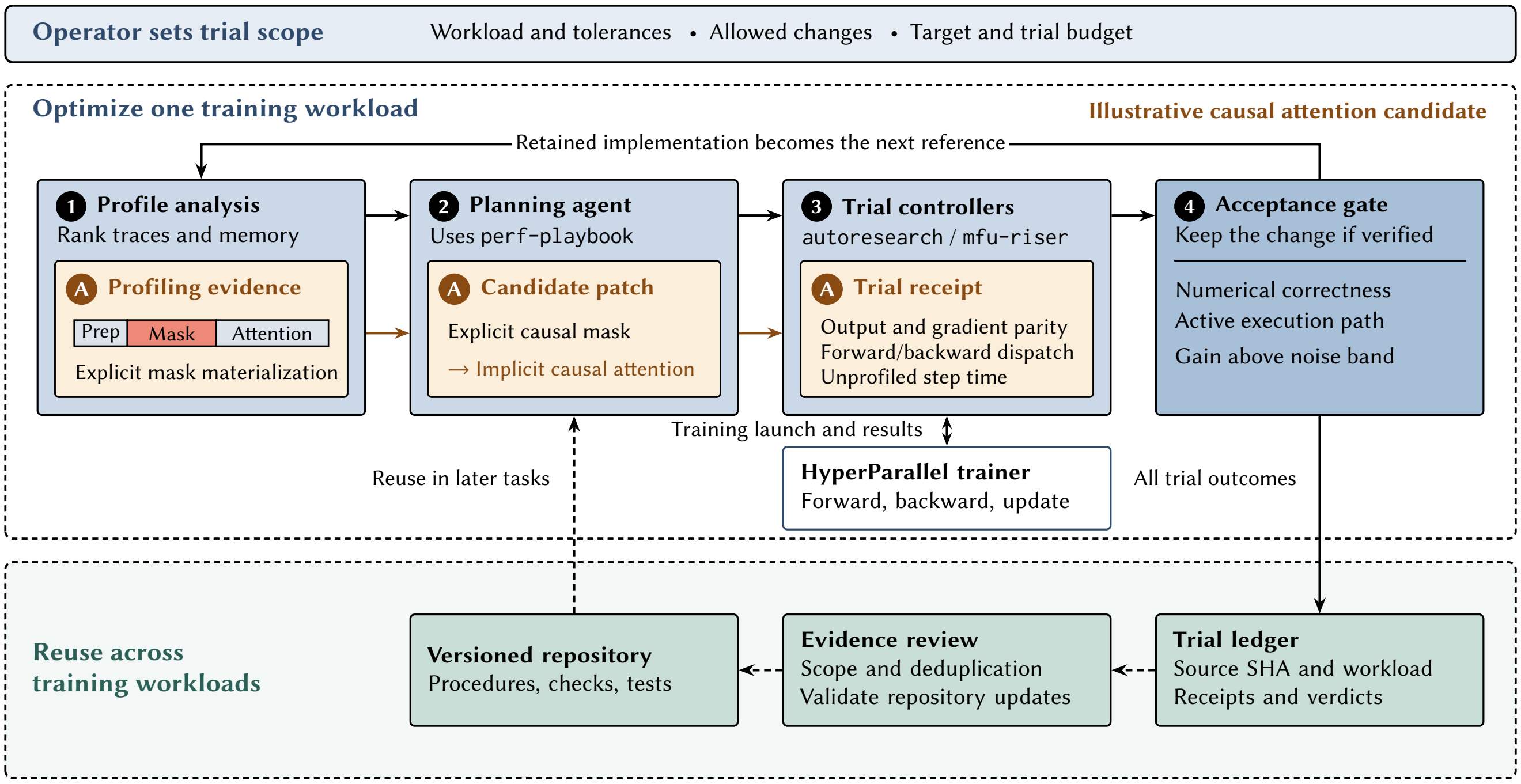
\begin{figure*}[t]
 \centering
 \definecolor{rsiInk}{HTML}{000000}%
\definecolor{rsiBlue}{HTML}{2F4A6B}%
\definecolor{rsiTeal}{HTML}{2C5F56}%
\definecolor{rsiModuleFill}{HTML}{CBD8E8}%
\definecolor{rsiGateFill}{HTML}{A8BFD8}%
\definecolor{rsiLearnFill}{HTML}{C9DED6}%
\definecolor{rsiContractFill}{HTML}{E7EDF4}%
\definecolor{rsiExecutionFill}{HTML}{FFFFFF}%
\definecolor{rsiLearningFill}{HTML}{F3F8F6}%
\definecolor{rsiCandidate}{HTML}{8A4B12}%
\definecolor{rsiCandidateFill}{HTML}{FBEEDA}%
\definecolor{rsiMaskFill}{HTML}{EE8877}%
\definecolor{rsiTraceFill}{HTML}{DCE3EA}%
\begin{tikzpicture}[
  x=1mm, y=1mm, text=rsiInk, font=\sffamily\fontsize{7.7}{9.3}\selectfont,
  panel/.style={rounded corners=2.4pt, line width=.7pt, draw=black,
    dash pattern=on 1.9pt off 1.4pt},
  heading/.style={anchor=west, align=left, inner sep=0pt,
    font=\sffamily\bfseries\fontsize{8.6}{10.2}\selectfont},
  component/.style={rounded corners=1.4pt, line width=.6pt,
    draw=black, fill=rsiModuleFill, align=left, text width=33.6mm,
    minimum height=12.8mm, inner xsep=2mm, inner ysep=1.1mm},
  module/.style={component, minimum height=27mm},
  module label/.style={anchor=west, inner sep=0pt},
  learning component/.style={component, fill=rsiLearnFill},
  execution flow/.style={-{Stealth[length=1.8mm]}, draw=black, line width=.8pt},
  learning flow/.style={-{Stealth[length=1.8mm]}, draw=black, line width=.8pt,
    dash pattern=on 2.2pt off 1.5pt},
  flow label/.style={inner sep=1.1pt, font=\sffamily\fontsize{7.3}{8.7}\selectfont},
  stage mark/.style={circle, fill=black, text=white, inner sep=0pt,
    minimum size=3.5mm, font=\sffamily\bfseries\fontsize{7.0}{8.0}\selectfont},
  candidate panel/.style={rounded corners=1.3pt, draw=black,
    fill=rsiCandidateFill, line width=.55pt},
  candidate mark/.style={circle, fill=rsiCandidate, text=white, inner sep=0pt,
    minimum size=3.6mm, font=\sffamily\bfseries\fontsize{7.2}{8.2}\selectfont},
  candidate heading/.style={anchor=west, inner sep=0pt, text=rsiCandidate,
    font=\sffamily\bfseries\fontsize{7.6}{9.0}\selectfont},
  candidate text/.style={anchor=west, inner sep=0pt,
    font=\sffamily\fontsize{7.2}{8.4}\selectfont},
  candidate flow/.style={-{Stealth[length=1.7mm]}, draw=rsiCandidate, line width=.8pt},
  trace segment/.style={draw=black, fill=rsiTraceFill, line width=.5pt},
  trace label/.style={inner sep=0pt, font=\sffamily\fontsize{6.8}{8.0}\selectfont}
]
  \path[use as bounding box] (0,0) rectangle (174,89.5);
  \draw[rounded corners=2.4pt, line width=.7pt, draw=black, fill=rsiContractFill]
    (0.3,82.7) rectangle (173.7,89.2);
  \draw[panel,fill=rsiExecutionFill] (0.3,28.0) rectangle (173.7,80.1);
  \draw[panel,fill=rsiLearningFill] (0.3,0.5) rectangle (173.7,25.3);

  \node[heading,text=rsiBlue] at (3.3,85.95) {Operator sets trial scope};
  \node[anchor=west,inner sep=0pt] at (49.0,85.95)
    {Workload and tolerances \enspace\textbullet\enspace Allowed changes
     \enspace\textbullet\enspace Target and trial budget};
  \node[heading,text=rsiBlue] at (3.3,77.2) {Optimize one training workload};
  \node[candidate heading,anchor=east] at (170.5,77.2)
    {Illustrative causal attention candidate};
  \node[heading,text=rsiTeal] at (3.3,12.9) {Reuse across\\training workloads};

  \node[module] (profile) at (22.8,55.7) {};
  \node[module] (planner) at (65.6,55.7) {};
  \node[module] (harness) at (108.4,55.7) {};
  \node[module,fill=rsiGateFill] (gate) at (151.2,55.7) {};
  \foreach \moduleLeft/\moduleNumber/\moduleTitle/\moduleDetail in {
    6.1/1/Profile analysis/Rank traces and memory,
    48.9/2/Planning agent/Uses \texttt{perf-playbook},
    91.7/3/Trial controllers/{\texttt{autoresearch} / \texttt{mfu-riser}},
    134.5/4/Acceptance gate/Keep the change if verified} {
    \node[stage mark] at (\moduleLeft+1.75,66.15) {\moduleNumber};
    \node[module label] at (\moduleLeft+4.6,66.15) {\textbf{\moduleTitle}};
    \node[module label] at (\moduleLeft,62.65) {\moduleDetail};
  }
  \draw[black,line width=.5pt] (134.5,59.9) -- (168.0,59.9);
  \node[module label] at (134.5,56.65) {Numerical correctness};
  \node[module label] at (134.5,52.85) {Active execution path};
  \node[module label] at (134.5,49.05) {Gain above noise band};
  \node[component,fill=white,draw=rsiBlue,minimum height=9.5mm] (trainer) at (108.4,33.8)
    {\textbf{HyperParallel trainer}\\Forward, backward, update};

  \foreach \exampleX/\exampleTitle in {
    22.8/Profiling evidence,65.6/Candidate patch,108.4/Trial receipt} {
    \begin{scope}[shift={(\exampleX,0)}]
      \draw[candidate panel] (-16.8,44.25) rectangle (16.8,59.9);
      \node[candidate mark] at (-13.75,56.65) {A};
      \node[candidate heading] at (-10.8,56.65) {\exampleTitle};
    \end{scope}
  }

  \begin{scope}[shift={(22.8,0)}]
    \draw[trace segment] (-14.6,50.1) rectangle (-8.5,53.1);
    \draw[trace segment] (1.7,50.1) rectangle (14.6,53.1);
    \draw[trace segment,fill=rsiMaskFill] (-8.5,50.1) rectangle (1.7,53.1);
    \node[trace label] at (-11.55,51.6) {Prep};
    \node[trace label] at (-3.4,51.6) {Mask};
    \node[trace label] at (8.15,51.6) {Attention};
    \node[candidate text] at (-14.6,46.9) {Explicit mask materialization};
  \end{scope}
  \begin{scope}[shift={(65.6,0)}]
    \node[candidate text] at (-14.6,51.6) {Explicit causal mask};
    \node[candidate text,text=rsiCandidate] at (-14.6,47.3)
      {$\rightarrow$ Implicit causal attention};
  \end{scope}
  \begin{scope}[shift={(108.4,0)}]
    \node[candidate text] at (-14.6,52.1) {Output and gradient parity};
    \node[candidate text] at (-14.6,49.25) {Forward/backward dispatch};
    \node[candidate text] at (-14.6,46.4) {Unprofiled step time};
  \end{scope}

  \node[learning component] (assets) at (65.6,12.9)
    {\textbf{Versioned repository}\\Procedures, checks, tests};
  \node[learning component] (review) at (108.4,12.9)
    {\textbf{Evidence review}\\Scope and deduplication\\Validate repository updates};
  \node[learning component] (ledger) at (151.2,12.9)
    {\textbf{Trial ledger}\\Source SHA and workload\\Receipts and verdicts};

  \coordinate (moduleFlow) at (0,65.1);
  \coordinate (exampleFlow) at (0,51.6);
  \draw[execution flow] (profile.east |- moduleFlow) -- (planner.west |- moduleFlow);
  \draw[execution flow] (planner.east |- moduleFlow) -- (harness.west |- moduleFlow);
  \draw[execution flow] (harness.east |- moduleFlow) -- (gate.west |- moduleFlow);
  \draw[candidate flow] (profile.east |- exampleFlow) -- (planner.west |- exampleFlow);
  \draw[candidate flow] (planner.east |- exampleFlow) -- (harness.west |- exampleFlow);
  \draw[execution flow] (gate.north) |- (87.0,73.3) -| (profile.north);
  \node[flow label,fill=rsiExecutionFill] at (87.0,73.3)
    {Retained implementation becomes the next reference};

  \draw[execution flow,{Stealth[length=1.5mm]}-{Stealth[length=1.5mm]}]
    (harness.south) -- (trainer.north);
  \node[flow label,anchor=east] at (106.1,40.35) {Training launch and results};
  \draw[execution flow] (gate.south) -- (ledger.north);
  \node[flow label,anchor=east] at (149.0,35.0) {All trial outcomes};

  \draw[learning flow] (ledger.west) -- (review.east);
  \draw[learning flow] (review.west) -- (assets.east);
  \draw[learning flow] (assets.north) -- (planner.south);
  \node[flow label,anchor=east] at (63.3,35.0) {Reuse in later tasks};
\end{tikzpicture}
 \caption{How HyperInfraRSI optimizes training on HyperParallel. In the
   upper loop, the planning agent selects a change within the operator's
   scope. The component controller (\texttt{autoresearch}) tests local
   edits. The training controller (\texttt{mfu-riser}) launches
   HyperParallel and checks the complete update. Marker \textbf{A} follows
   a causal attention candidate from the profiled mask allocation to the
   patch and the evidence used to judge it. Solid arrows follow one
   workload. Dashed arrows show how trial records become versioned
   procedures and checks for another workload.}
 \Description{At the top, the operator specifies the workload, tolerances,
   allowed changes, target and budget. The planning agent reads the profile
   and the playbook and passes a proposal to the trial controllers.
   Marker A links the explicit mask in a trace, the proposed implicit
   causal attention patch and a receipt for numerical agreement, forward
   and backward dispatch and unprofiled timing. HyperParallel executes
   the training updates. A successful change becomes the new reference.
   A lower loop connects all trial outcomes to evidence review and to
   reusable procedures, checks and tests for later planning.}
 \label{fig:architecture}
\end{figure*}

HyperParallel (HP) runs the model, its distributed communication and the
optimizer. HyperInfraRSI operates across runs of that framework. In the
prefetch example, timing the host iterator locates a call site worth
changing. Timing complete updates shows what that repair saves in
training. Figure~\ref{fig:architecture} shows how the planning agent and
trial controllers connect these decisions, and how a later workload can
reuse the conditions and checks behind a successful change.

\begin{figure*}[t]
  \centering
  \includegraphics[width=\textwidth]{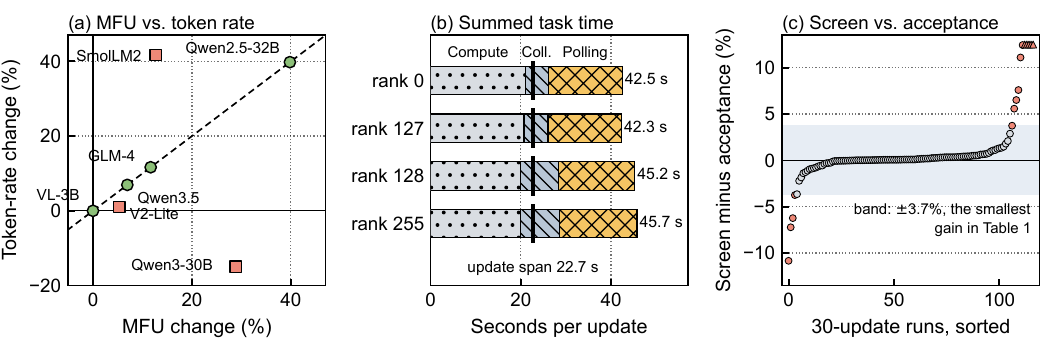}
  \caption{Three measured ways a training number misleads, each addressed by one
    part of the design. (a) Section~\ref{sec:contract}: relative change in MFU
    against relative change in effective token rate, from each model's phase start
    to its qualified endpoint. Circles keep the sequence length and lie on the
    diagonal even where the global batch changes; squares change it and leave the
    diagonal, Qwen3-30B-A3B in the opposite direction. (b)
    Section~\ref{sec:attribution}: per-operation task time summed over one
    profiled update of the 256-die campaign, by class, for the four ranks captured
    at milestone A of Figure~\ref{fig:timeline}(b). The sums reach 42.3--45.7~s
    for a 22.7~s update, marked by the vertical bar. (c)
    Section~\ref{sec:admission}: for each of 117 30-update runs, mean update time
    over the screen window (updates 4--8) minus that over the acceptance window
    (9--30) of the same run. Fifteen fall outside $\pm$3.7\%, the smallest
    fixed-work gain in Table~\ref{tab:fixed-pairs}; in four of them the screen
    window is the faster one. Triangles are clipped at the axis limit.}
  \Description{Left, a scatter of seven models: four green circles on the
    diagonal where MFU and token rate change equally, and three red squares off
    it, one with MFU up 28.8 percent and token rate down 14.9 percent. Middle,
    four horizontal bars of summed task time from 42.3 to 45.7 seconds, split
    into compute, collective and polling-wrapper tasks, with a vertical bar at the
    22.7 second update. Right, 117 sorted dots of screen-minus-acceptance
    difference, most within a shaded plus or minus 3.7 percent band and fifteen
    outside it, from minus 10.8 to plus 22.5 percent.}
  \label{fig:challenges}
\end{figure*}

Model FLOPs utilization (MFU)~\cite{palm} depends on the work counted per
token as well as on execution time. In our Qwen3-30B-A3B campaign,
doubling the context from 16K to 32K increased attention work per token.
MFU rose from 28.02\% to 36.10\%, while effective throughput fell from
2,632 to 2,239 tokens/s/die (Figure~\ref{fig:challenges}(a)).
HyperInfraRSI therefore keeps a separate reference for each workload
and measures the effect of an implementation change at fixed work.

The same problem recurs below the headline. Summing per-operation task time
over one profiled update of our 256-die campaign gives 42.5~s for an update
that takes 22.7~s, because concurrent tasks and polling wrappers are each
counted in full (Figure~\ref{fig:challenges}(b)). And within single 30-update
runs of one configuration, the short window used to screen candidates and the
window used to accept them disagree by more than the smallest gain we report in
15 of 117 runs (Figure~\ref{fig:challenges}(c)). These observations determine
how HyperInfraRSI evaluates a proposed optimization. It fixes the useful work
before interpreting MFU (Section~\ref{sec:contract}), resolves overlapping
events before estimating savings (Section~\ref{sec:attribution}), and repeats
unprofiled timing before accepting a gain (Section~\ref{sec:admission}).

Parallel planners, profilers and specialized kernels offer ways to find
or implement a faster training path~\cite{alpa,dpro,flashattention}.
Adopting one in a running model still requires a decision. The planner
needs to know which call site to change, which work and numerical
properties to preserve, and how much time the change can remove from an
update. Those conditions also determine when it is worth testing the
same idea on a second model.

We make three contributions.

\begin{itemize}
  \item An agent-driven optimization system that connects a planning
    agent to executable trials on HyperParallel. The agent ranks changes
    by recoverable update time. The controller tests numerical behavior,
    verifies dispatch and times complete updates before advancing the
    reference.
  \item Training results for seven model workloads and a 256-die campaign.
    Fixed-workload trials measure the gains from individual changes and
    combined implementations. A multimodal input stall and a target on
    two supernodes show how profile evidence guides different decisions.
  \item A repository of versioned optimization procedures and executable
    checks. Comparing two frozen versions on the same bring-up suite
    isolates an improvement from 2 of 8 to 8 of 8 correct verdicts.
\end{itemize}

\section{System overview}
\label{sec:overview}

\subsection{Planning and execution}
\label{sec:implementation}

The operator specifies the runnable training configuration, the target, the
changes allowed and the compute budget. HyperInfraRSI implements the search
with a language-model planning agent, a versioned playbook and two trial
controllers (Figure~\ref{fig:architecture}). The agent reads rank-level
traces, prior trial outcomes and the relevant \texttt{perf-playbook} entry.
It weighs exposed time and available memory, edits the selected call
site or configuration, and predicts what should change in the trace. The same trial
interface can evaluate an implementation supplied by an engineer.

Consider the causal attention candidate marked \textbf{A}. A trace shows
time spent building a square mask. When each row holds one unpadded
sequence with full causal attention, the playbook suggests passing the
causal flag to the backend. At the observed tensor shape, the agent can use
\texttt{autoresearch} to benchmark the patch and compare its outputs and
gradients with the reference.

For a training trial, \texttt{mfu-riser} launches HyperParallel through a
Linux adapter. HyperParallel executes the forward pass, backward pass and
optimizer step. The trial record links the candidate revision to numerical
checks, evidence of forward and backward dispatch, and unprofiled update
times. A failed check leaves the reference in place and gives the agent
a reason to revise its proposal. An accepted change becomes the next
reference.

Across workloads, RSI improves the repository available to the planner.
For candidate \textbf{A}, the next planner reuses the conditions on mask
geometry and the dispatch checks. It measures the gain on the new model
(Table~\ref{tab:fixed-pairs}). Section~\ref{sec:learning} explains how
trial evidence can prompt a revision to a procedure or check.
Section~\ref{sec:repository} measures repository improvement on a separate
task by comparing two versions of the bring-up checks on the same four models.

\subsection{Workload identity}
\label{sec:contract}

The controller starts from a runnable checkpoint and a declared training
workload. Its identity covers the model configuration and revision, initial
state, input identity, optimizer and update rules, precision, routing mode,
parallel layout and resources, and the counting and timing conventions.
The full measurement includes forward, backward, gradient preparation, and
optimizer update. Execution records identify the dispatched operators
and the ranks that completed each stage.

A configuration field can change what the model computes or how the same
computation is scheduled. For example, changing an attention backend
can preserve masks and gradients, while changing the number of routed
experts changes the model workload. A candidate records the expected
invariants before execution. The check includes actual supervised positions,
packing boundaries, and gradients where these are affected. Across a layout
change, the numerical reference is the same logical initial state, assembled
with the declared shard placements. Identical random seeds alone are
insufficient for that comparison.

The contract can allow a separate batch- or sequence-capacity sweep. Every
allowed workload change creates a linked series. It retains the earlier
result and declares the new geometry and reference. A capacity choice is
evaluated against its own numerical reference. This keeps the effect of a
larger update distinct from the effect of a faster implementation at fixed
work. It also allows a system to use all permitted headroom without
implicitly changing the training task behind an efficiency claim.

\begin{figure*}[t]
  \centering
  \begin{minipage}[b]{0.485\textwidth}
    \centering
    \definecolor{ctFull}{HTML}{EE8877}%
    \definecolor{ctSampled}{HTML}{8CBF78}%
    \definecolor{ctBatch}{HTML}{F5C563}%
    \definecolor{ctInk}{HTML}{253447}%
    \definecolor{ctRule}{HTML}{AAB5BC}%
    \begin{tikzpicture}[
      x=1mm, y=1mm, inner sep=0pt, outer sep=0pt,
      heading/.style={anchor=west, text=ctInk, font=\sffamily\bfseries\fontsize{8.1}{9.2}\selectfont},
      case title/.style={anchor=west, font=\sffamily\bfseries\fontsize{8.5}{9.6}\selectfont},
      detail/.style={anchor=west, font=\sffamily\fontsize{7.8}{8.8}\selectfont},
      example/.style={detail, font=\sffamily\itshape\fontsize{7.8}{8.8}\selectfont},
      key/.style={anchor=west, font=\sffamily\fontsize{7.5}{8.5}\selectfont},
      run marker/.style={draw=black, line width=.55pt, line join=round},
      transition/.style={-{Stealth[length=1.8mm,width=1.5mm]}, draw=ctInk, line width=.75pt},
      pics/full/.style={code={\path[run marker,fill=ctFull]
        (0,1.48) -- (-1.40,-.96) -- (1.40,-.96) -- cycle;}},
      pics/sampled/.style={code={\path[run marker,fill=ctSampled] (0,0) circle[radius=1.24mm];}},
      pics/batch/.style={code={\path[run marker,fill=ctBatch]
        (0,1.55) -- (1.55,0) -- (0,-1.55) -- (-1.55,0) -- cycle;}}]
      \path[use as bounding box] (0,0) rectangle (84.6,68.0);
      \node[heading] at (.6,64.5) {Candidate change};
      \node[heading,anchor=center] at (41.1,64.5) {Ref.\,\(\to\)\,cand.};
      \node[heading] at (52.0,64.5) {Valid comparison};
      \draw[ctInk,line width=.65pt] (.6,61) -- (84.1,61);
      \foreach \rowY in {43.5,26.0} {
        \draw[ctRule,line width=.3pt] (.6,\rowY) -- (84.1,\rowY);
      }
      \draw[ctInk,line width=.55pt] (.6,8.5) -- (84.1,8.5);

      \foreach \rowY/\change/\caseText/\fromMark/\toMark/\outcome/\ruleText in {
        52.25/{Same work per update}/{Parameter prefetch}/sampled/sampled/{Implementation pair}/{Speedup $=t_{\mathrm{ref}}/t_{\mathrm{cand}}$},
        34.75/{Global batch only}/{GBS 512 or 1,024}/sampled/batch/{Capacity series}/{Reference per batch size},
        17.25/{Other workload change}/{DSpark anchor sampling}/full/sampled/{Linked series}/{New reference}} {
        \node[case title] at (.6,\rowY+2.35) {\change};
        \node[example] at (.6,\rowY-2.35) {\caseText};
        \pic at (35.8,\rowY) {\fromMark};
        \draw[transition] (38.1,\rowY) -- (44.1,\rowY);
        \pic at (46.4,\rowY) {\toMark};
        \node[case title] at (52.0,\rowY+2.35) {\outcome};
        \node[detail] at (52.0,\rowY-2.35) {\ruleText};
      }
      \foreach \keyX/\shapeName/\legendText in {
        2.3/full/{Full anchors},28.0/sampled/{Sampled anchors},61.4/batch/{Larger batch}} {
        \pic at (\keyX,3.65) {\shapeName};
        \node[key] at (\keyX+2.65,3.65) {\legendText};
      }
    \end{tikzpicture}\\[1pt]
    {\small (a) Classifying a candidate change}
  \end{minipage}\hfill
  \begin{minipage}[b]{0.485\textwidth}
    \centering
    \includegraphics[width=\linewidth]{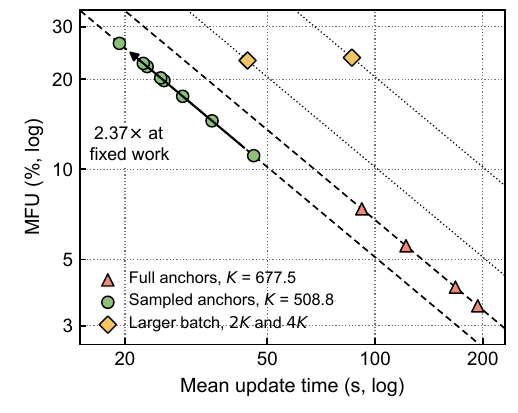}\\[1pt]
    {\small (b) The invariant that makes the rule checkable}
  \end{minipage}
  \caption{The workload contract for DeepSeek V4.1 Flash on 256 dies.
    (a) Arrows pair reference and candidate workloads. A speedup comparison
    requires matched work and a shared numerical reference. Checks cover
    masks, supervised positions, active experts, and gradients.
    (b) At fixed work, device count, and peak throughput, $\mathrm{MFU}\,t=K$
    for mean update time $t$, giving a slope of $-1$ on log axes.
    All four full-anchor and eight sampled-anchor milestones lie within
    0.001\% of their respective lines. Doubling or quadrupling the
    sampled-anchor batch size gives $2K$ or $4K$.}
  \Description{Left, each row links a reference to an example candidate.
    Two circles connect sampled-anchor implementations with the same work,
    for which the ratio of mean update times is a speedup. A circle and a
    diamond show a batch-only change from the sampled-anchor configuration.
    Each batch size uses its own numerical reference. A triangle and a
    circle show the change from full anchors to sampled anchors. This starts
    a linked series with a new reference and retains the earlier result.
    Right, a log-log scatter of MFU against mean update time. Four full-anchor
    triangles lie on one dashed line, eight sampled-anchor circles on a
    second, and two larger-batch diamonds on dotted lines at two and four
    times the sampled-anchor work. An arrow along the circles is labelled
    2.37 times at fixed work.}
  \label{fig:contract}
\end{figure*}

Figure~\ref{fig:contract}(a) applies the rule to three changes from the
256-die campaign. At fixed model work, device count and peak throughput,
MFU times mean update time is constant. Runs in one series must therefore
lie on a line of slope $-1$ on log axes (Figure~\ref{fig:contract}(b)).
A point off that line prompts a check of the workload, FLOP count and
timing window before its time ratio can be interpreted.

\subsection{Utilization and complete-step time}
\label{sec:utilization}

Let \(F_i\) be the model FLOP count and \(t_i\) the synchronized
complete-update time for update \(i\) in a declared window \(W\).
On \(D\) dies of declared peak throughput \(P\) FLOP/s each, we compute
\[
 \mathrm{MFU}=100\frac{\sum_{i\in W} F_i}{DP\sum_{i\in W}t_i}.
\]
Throughput (tokens/s/die) divides the global count of effective tokens
by \(D\sum_{i\in W} t_i\). For supervised objectives we also report
input tokens/s/die. We report the aggregation window and timing
boundary. Job initialization and retries are tracked in the optimization
budget separately.

We count useful arithmetic for the declared training objective using the
model architecture and runtime geometry. Independent causal segments
contribute their valid query--key pairs. Sparse and compressed attention
use their visible keys per query. MoE work follows the active experts,
and mixed linear and softmax blocks have separate terms. Multimodal runs
use the image grids, visual attention windows, and supervised vocabulary
rows. A dense and a sparse projection for the same supervised objective
therefore receive the same useful-work numerator. Archived full-square
attention estimates remain available for replay.

Hardware FLOPs utilization (HFU) instead counts executed device arithmetic
within the measurement scope. Recomputation and optimizer arithmetic
contribute to HFU when measured or supported by a disclosed estimate.
Communication and host transfers are reported as time and traffic. A
partial estimate must state its covered ranks, intervals, and arithmetic.
We retain those scope labels when presenting MFU and HFU side by side.

\section{Evidence-guided training optimization}
\label{sec:method}

\subsection{From a timeline to a recoverable interval}
\label{sec:attribution}

The planner first needs an estimate of recoverable time. A collective
that overlaps useful computation still appears in the collective's total,
although shortening it may leave the end of the update unchanged.
HyperInfraRSI therefore partitions the measured timeline into compute,
communication, overlap and idle intervals. It retains the rank, step and
stage for each interval so a hypothesis can be checked on the path that
produced it.

\begin{figure}[t]
  \centering
  \includegraphics[width=\columnwidth]{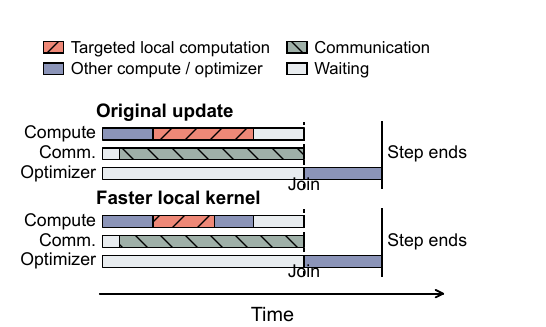}
  \caption{Why a faster kernel need not shorten the update. The targeted local
    computation shrinks, yet communication still holds the join and the update
    ends at the same instant. This figure is a schematic: it carries no
    measurement, and the widths show the mechanism rather than a trace. The
    accounting in Section~\ref{sec:method} exists to tell the two outcomes
    apart on real runs.}
  \Description{Two stacked schematic timelines, each with a compute lane, a
    communication lane and an optimizer lane. In the second the targeted
    segment of the compute lane is shorter, but the communication lane, the
    join and the end of the step are unchanged.}
  \label{fig:update-join}
\end{figure}

Figure~\ref{fig:update-join} illustrates the decision. A shorter kernel
can leave the optimizer waiting on the same outstanding communication.

\begin{figure*}[t]
  \centering
  \includegraphics[width=\textwidth]{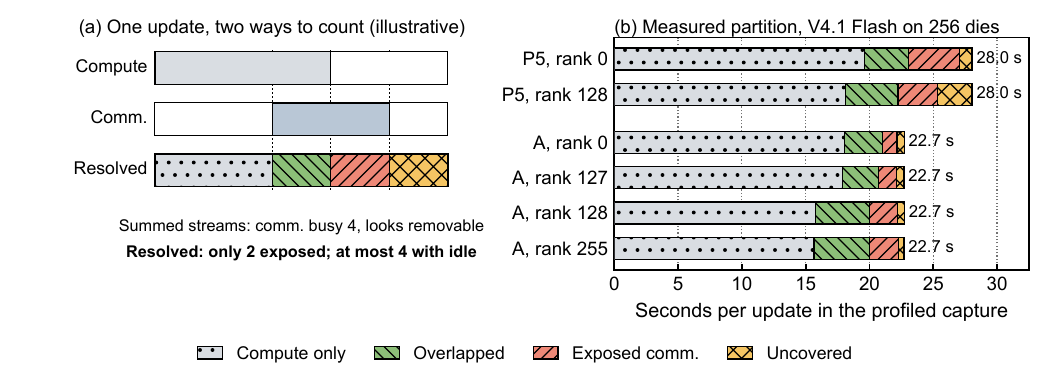}\\[3pt]
  \includegraphics[width=\textwidth]{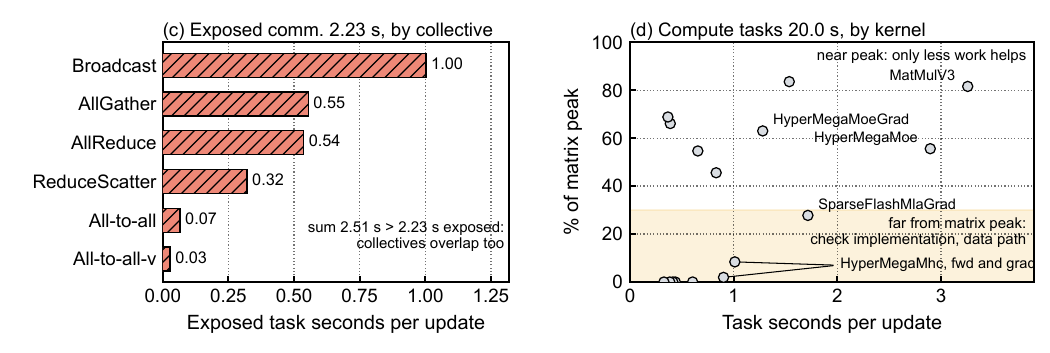}
  \caption{Attributing an update's time before choosing a change. (a) An
    illustrative update. Summing each stream's busy time credits communication
    with 4 units, but resolving the streams against one timeline shows that only
    2 are exposed, and at most 4 are recoverable even counting the idle tail.
    (b) Measured partitions of one profiled update on the 256-die DeepSeek V4.1
    Flash campaign, for the ranks captured at milestones P5 and A of
    Figure~\ref{fig:dsv41-climb}. The four classes sum exactly to each capture's
    device span. Between the two milestones, exposed communication on rank~0
    falls from 3.98 to 1.16~s; spans are profiled captures rather than clean
    update times. (c) and (d) open the same capture on rank~128 at milestone~A. Exposed
    communication, 2.23~s, is led by one 1.00~s broadcast; per-collective task times sum
    to more than the interval because collectives overlap one another. Compute
    tasks are placed by time and by share of matrix peak: near peak only less
    work helps, while time far from it, such as the mHC kernels, points at the
    implementation and data path. These are two of the four diagnostic branches
    of Section~\ref{sec:attribution}; the pipeline and memory branches have no
    capture in this record.}
  \Description{Top left, an illustrative timeline with a compute stream and a
    communication stream that overlap, and a resolved row split into compute
    only, overlapped, exposed communication and uncovered intervals. Top right,
    six horizontal stacked bars of measured partitions at milestones P5 and A.
    Bottom left, exposed task time on rank 128 by collective, led by a 1.00
    second broadcast. Bottom right, compute kernels placed by seconds per update
    and percent of matrix peak, with MatMulV3 near 80 percent and the mHC
    kernels below 10 percent in a shaded low-efficiency band.}
  \label{fig:timeline}
\end{figure*}

Figure~\ref{fig:timeline}(a) shows the difference on a small update: summing
the communication stream credits it with twice the time that is actually
exposed. Resolving the timeline turns one profiled update into a partition of
its span, which is what makes captures comparable across ranks and milestones
(Figure~\ref{fig:timeline}(b)).

The profiler records the rank, step and stage for each interval. In
pipeline-parallel training, it also needs the microbatch identifier to
align a receive with the corresponding upstream send. This alignment
determines whether a wait observed on one stage originated in another.

The next diagnostic depends on which class dominates the resolved timeline,
and Figure~\ref{fig:timeline}(c) and (d) follow two of the branches on a real
capture, down to the collective and the kernel. When a pipeline stage
waits for an activation, the agent checks which upstream operations
delayed the send. When an exposed collective
dominates, the agent compares arrival times and message geometry to
distinguish rank skew from transfer cost. It can then consider scheduling,
communication overlap, or topology-aware placement. A memory-bound
candidate compares active allocations, reserved space, and allocation
retries at the same phase. It compares the lifetime of activations,
unsharded weights, gradients, and optimizer state rather than treating
each as an independent peak.

On a compute hotspot, the agent maps kernels to the module call sites
and records real tensor shapes, data types, layouts, and the backward
path. It checks the training framework and device runtime for available
implementations before developing a replacement. A positive switch in
the configuration is a request to a dispatcher. The experiment checks
the executed operator or its runtime engagement receipt. For a well
optimized module, the profiler can also estimate shape-specific
throughput and memory bandwidth where the counters support the reported
scope. This lets the planner consider whether reducing work, improving
the data path, or rewriting the kernel has the larger plausible benefit.

\subsection{Ordering candidates against a remaining deficit}
\label{sec:candidate-ordering}

Exposed time alone does not order candidates. Two changes that remove the same
number of seconds are not equally worth testing: one may cost a kernel rewrite,
one may raise the memory peak at a stage where the update is already blocked,
and one may be invalidated by a change retained earlier. The ordering principle
we use is that a candidate earns a trial by the time it removes from the
current deficit, discounted by what the evidence for it supports, and that this
ordering is recomputed after any change that moves the peak or the overlap.
The harness derives the remaining deficit from the measured update time.

Each proposal identifies a call site or schedule, the expected change in
the trace and a test that could rule it out. For candidate \textbf{A} in
Figure~\ref{fig:architecture}, implicit causal attention should remove the
explicit mask allocation. A paired probe at the training shape checks
causal outputs and gradients. The device trace establishes which forward
and backward kernels actually ran. Unprofiled updates then measure the net
gain. The simple causal switch applies to a complete unpadded causal
sequence per row. Packed or padded inputs require an implementation that
respects their segment boundaries and masks.

At fixed model work, devices, and peak normalization, a current mean
time \(\bar t\) and utilization \(u\) give a target time
\[
 t_{\mathrm{goal}} = \bar t \frac{u}{u_{\mathrm{goal}}},
 \qquad
 \Delta t = \max(0, \bar t - t_{\mathrm{goal}}).
\]
The harness reports these values from the current valid measurement.
The planner compares \(\Delta t\) with the amount of exposed time a
candidate could remove. For several overlapping changes, it examines
their union on the relevant ranks. It then uses implementation cost,
available memory, and confidence in the evidence to order tests. This
ranking is a policy exercised by the agent. Candidate selection can also
be supplied by a fixed strategy for a controlled experiment.

Target-aware planning matters once total improvement must exceed the
time attributable to one local operation. When a candidate can remove
only a small fraction of a remaining deficit, the agent can test a larger
scope such as layer placement, activation lifetimes, or a module
replacement. When competing candidates exchange memory for time, the
planner records saved complete-step seconds per incremental GiB, checks
the combined peak, and re-profiles after a material change. Memory use
and overlap can interact after an earlier candidate is retained. The
ledger records why a previously unhelpful candidate becomes relevant
again, for example when an independent change reduces the peak at a
blocked dependency.

An archived four-layer Kimi K3 workload illustrates how memory pressure
changes that decision. On eight dies at 4K with learned routing, restoring
parameter resharding after the forward pass recovered memory headroom,
and allocation retries disappeared from the profile. Across the full
campaign the rate rose from 649.36 to 2,107.14 effective tokens/s/die
(6.27\% to 20.35\% MFU). The endpoint aggregates updates 3--30 of two
independent runs, with a separate scalar trajectory check. The paired
trial identifies the memory effect of resharding, while the throughput
ratio measures all retained changes.

\begin{figure*}[t]
  \centering
  \includegraphics[width=\textwidth]{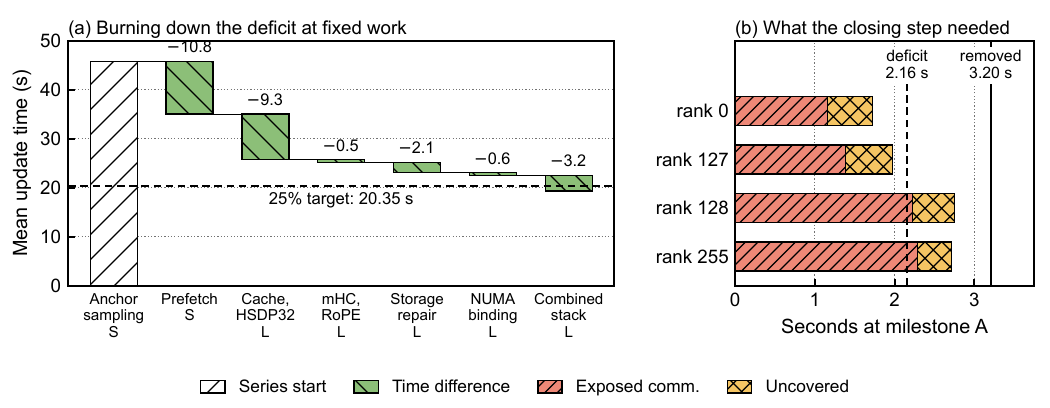}
  \caption{Ordering against a remaining deficit on the 256-die DeepSeek V4.1
    Flash record. (a) At fixed work the time a target needs is the same for the
    whole series, $t_{\mathrm{goal}} = K/u_{\mathrm{goal}}$: with $K = 508.82$
    and the declared 25\% target it is 20.35~s. Each bar after the first is the
    difference between successive displayed measurements. The failed
    17.55\% screen appears only in Figure~\ref{fig:dsv41-climb}. Labels
    S and L identify windows 4--8 and 9--30. The 9.3~s difference spans
    both windows and includes intervening changes. (b) At milestone A the deficit was 2.16~s, while exposed
    communication and uncovered time on the four profiled ranks totalled
    1.72--2.75~s per rank. The combined implementation saved about 3.20~s
    per update, more than the available time in those two classes on
    any of the four sampled ranks.}
  \Description{Left, a waterfall of mean update time for the sampled-anchor
    series: a 45.8 second start, then steps of 10.8, 9.3, 0.5, 2.1, 0.6 and
    3.2 seconds between successive displayed measurements, with a dashed line at the 20.35 second target that
    only the last step crosses. Right, four horizontal bars of exposed
    communication plus uncovered time at milestone A, from 1.72 to 2.75 seconds,
    with a dashed line at the 2.16 second deficit and a solid line at the 3.20
    seconds the closing step removed.}
  \label{fig:deficit}
\end{figure*}

On the 256-die DeepSeek V4.1 Flash series, the 25\% MFU target sets the
same time budget for every sampled-anchor configuration
(Figure~\ref{fig:deficit}(a)). After CPU affinity tuning, the update
still exceeded that budget by 2.16~s. Exposed communication and uncovered
time accounted for 1.72--2.75~s per update on the four profiled ranks
(Figure~\ref{fig:deficit}(b)). On each of those ranks the interval was
smaller than the roughly 3.20~s subsequently saved by a combined
implementation. This observation bounds the savings those intervals
could explain on the sampled ranks. Section~\ref{sec:archival} reports
the complete-update measurement.

\subsection{Admitting a change on complete-update evidence}
\label{sec:admission}

A measured improvement is not yet an admissible one. A short window can report
a gain that a longer one does not reproduce; a configuration switch can be
accepted by the dispatcher and silently fall back to another implementation;
and a change can be fast because it no longer computes what the objective
requires. These failures all produce a plausible number, so admission cannot
rest on the number alone. Our rule is that a candidate is retained only when
the same source and workload yield a correct result, a receipt showing the
intended path actually executed, and a gain above the declared noise band on a
complete-update window. The controller enforces that rule as a fixed sequence
of stages.

\begin{algorithm}[t]
  \caption{One bounded trial in the HyperInfraRSI controller}
  \label{alg:trial}
  \small
  \begin{algorithmic}[1]
    \Require retained source $S^\ast$ with mean update time $t^\ast$; frozen
      workload contract $W$; candidate $c$; declared noise band $\delta$
    \Ensure the source to retain; every outcome is written to the ledger
    \State snapshot $c$ and resolve its run configuration under $W$
    \If{the launch yields no valid measurement}
      \State \textsc{Record}$(c, \textit{no valid run})$; \Return $S^\ast$
    \EndIf
    \State precheck compatibility and correctness at training shapes
    \State $t_s \gets$ unprofiled screen over a short post-warmup window
    \If{the window is incomplete, or the intended path is not engaged on
      every rank}
      \State \textsc{Record}$(c, \textit{failed in window})$; \Return $S^\ast$
    \EndIf
    \If{$t^\ast - t_s \le \delta$}
      \State \textsc{Record}$(c, \textit{slower})$; \Return $S^\ast$
    \EndIf
    \State run the numerical gate that the change type selects
    \If{the gate fails}
      \State \textsc{Record}$(c, \textit{numerically off})$; \Return $S^\ast$
    \EndIf
    \State $t_a \gets$ independent unprofiled run over 30 updates
    \If{$t^\ast - t_a \le \delta$}
      \State \textsc{Record}$(c, \textit{not reproduced})$; \Return $S^\ast$
    \EndIf
    \State capture an independent profile, for diagnosis only
    \State \textsc{Record}$(c, \textit{qualified})$; \Return $c$
  \end{algorithmic}
\end{algorithm}

\begin{figure}[t]
  \centering
  \includegraphics[width=\columnwidth]{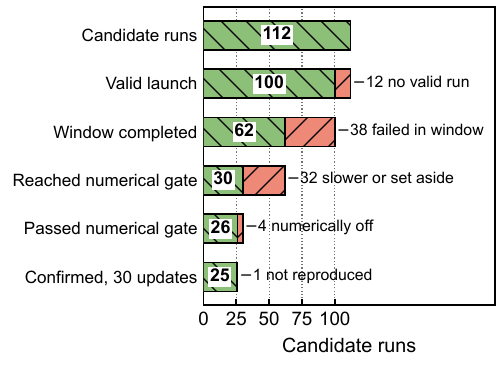}
  \caption{Where the seven-model campaign's 112 candidate runs left
    Algorithm~\ref{alg:trial}. Each run is counted once, at the exit its own
    record reached; a candidate can contribute more than one run. Diagnostic
    runs (58) and control arms (32) are not candidates and are excluded. Every
    exit is exercised, including the two that a faster screen alone would
    miss: four runs failed the numerical gate, and one passed it but did not
    reproduce its gain over 30 updates.}
  \Description{A horizontal funnel of six rows. From 112 candidate runs, 100
    launched validly, 62 completed their window, 30 reached the numerical gate,
    26 passed it, and 25 were confirmed over 30 updates. A red segment on each
    row shows the runs that left at that stage: 12, 38, 32, 4 and 1.}
  \label{fig:funnel}
\end{figure}

The acceptance rule changed which implementations survived the seven-model
campaign (Algorithm~\ref{alg:trial}, Figure~\ref{fig:funnel}). Of 112
candidate runs, 25 reached confirmation over 30 updates. Four failed the
numerical check, including three with faster screens. On GLM-4, a packed
SwiGLU saved 0.82~s per update in screening, but its tenth-update gradient
norm differed by 6.38\% from the reference, beyond the declared 5\%
tolerance. The controller retained the reference, preserving the gradient
criterion used by subsequent trials.

The HyperInfraRSI controller snapshots candidate sources and resolves its run
configuration. A bounded trial consists of a compatibility and correctness
precheck, an unprofiled benchmark, an independent profile capture,
complete validation, and cleanup. Its benchmark and validation
receipts refer to the same source and workload. Shell wrappers and
trainers provide the launch and validation operations. The controller
verifies their declared evidence, records the timing and status, and
requires a correct and engaged candidate for promotion.

Performance screening uses a short post-warmup window. If the effect
exceeds the declared noise threshold, a full acceptance series tests the
candidate with the extended window and numerical policy. The controller
retains the best accepted source and can independently confirm it before
declaring a target reached. A failure at any stage, an inactive path,
an incomplete rank set, and apparent improvements within measurement
noise remain visible in the ledger. Every accelerator trial, including
rejected candidates and confirmations, contributes to the cost account.

Numerical checks depend on what changed. An operator replacement can
compare outputs and gradients at actual training shapes and dtypes.
Full-model trajectories hold initial state, inputs, and update count
fixed. Trials involving sharded updates or aliases also check the
affected layout and gradient paths. For stochastic operations,
repeated controls using the same implementation characterize variation
before the numerical policy is set. The performance confirmation
has its own measurement window.

\section{Learning from completed trials}
\label{sec:learning}

\begin{figure*}[t]
  \centering
  \includegraphics[width=\textwidth]{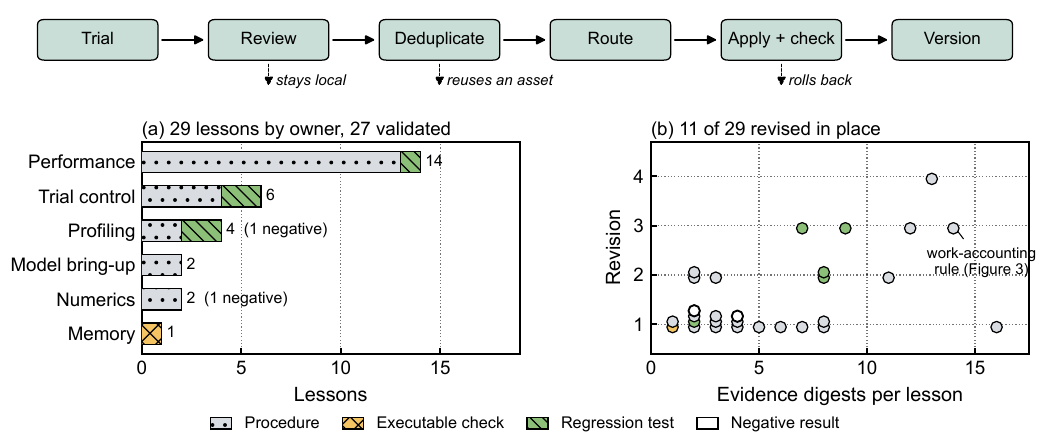}
  \caption{How completed trials become repository experience. Top: the review
    path; dashed exits are the three ways an observation leaves it without a new
    asset. (a) The 29 lessons the registry holds, by owning skill and by where
    each landed. (b) Each lesson's evidence digests against its revision: 11
    lessons were revised in place as new evidence arrived rather than added
    again, and the two open markers are lessons recorded as negative results.
    The work-accounting rule behind Figure~\ref{fig:contract} carries 14 digests
    and is in its third revision.}
  \Description{A row of six labelled stages, trial, review, deduplicate, route,
    apply and check, and version, with three dashed exits. Left, horizontal bars
    of lessons per owning skill, 14 for performance down to 1 for memory, split
    into procedures, executable checks and regression tests. Right, a scatter of
    revision against evidence digests per lesson, most at revision one and eleven
    at revisions two to four.}
  \label{fig:lesson}
\end{figure*}

The causal attention example illustrates what survives a trial. The
\texttt{perf-playbook} entry for mask materialization recommends comparing
explicit and implicit masking at the observed shape before rewriting a
kernel. It specifies the required causal geometry and checks of outputs,
gradients and backend dispatch. A subsequent planner can therefore reuse the
experiment on a new model and measure that model's gain. The reported
speedup belongs to the workload on which it was measured.

One procedure has a recorded three-revision history
(Figure~\ref{fig:lesson}). The first revision of the packed-attention
work-accounting rule required counting the actual segments and checking
that the backend preserved their boundaries. Vision-language workloads
prompted the second revision to count decoder and visual work from runtime
shapes and to specify the causal-pair FLOP convention before a trial.
The third revision followed a SmolLM2 comparison in which moving from 8K
to 9K raised nominal MFU while token throughput fell. The corresponding
9K implementation pair improved both metrics. The revised rule calls for
a fixed-work pair for a speedup and reports effective throughput when
capacity changes. Its 14 evidence digests link all three revisions to
observations. This rule also explains why the two DeepSeek anchor
geometries in Section~\ref{sec:archival} require separate references.

Each lesson links the tested mechanism and its preconditions to the trial
evidence. Before changing a procedure, the learning tool retrieves
related entries and checks their source versions. A revision runs its
declared tests and records the outcome. Keeping these revisions allows
a later experiment to hold the model and checks fixed while changing the
repository version (Section~\ref{sec:repository}).

\section{Evaluation}
\label{sec:evaluation}

The evaluation follows decisions made with HyperInfraRSI. On Qwen3.5-9B,
a component comparison identifies a viable backend and a fixed-work training
trial tests how much of the gain survives a full update
(Section~\ref{sec:successive-changes}). On Qwen2.5-VL-3B, host timings
redirect the search twice (Section~\ref{sec:vlm-performance}).
Table~\ref{tab:fixed-pairs} reports seven matched implementation changes.
The 256-die archive tests how the system identifies a comparable reference
and bounds the time a proposed change could recover
(Section~\ref{sec:archival}). Finally, we measure what changed in the
checks available to a later task and account for accelerator time
(Sections~\ref{sec:repository} and~\ref{sec:search-cost}).

\subsection{Measurement and numerical controls}

For the seven fixed-workload pairs, we time complete optimizer updates
9--30 of each 30-update performance run, including any slow updates in
that window. Independent diagnostic profiles identify critical-path costs.
We aggregate model FLOPs and effective tokens over the complete measurement
window before dividing by elapsed time. We use a declared dense BF16
peak of 353~TFLOP/s per die. Ordinary causal attention contributes
$\sum_i s_i(s_i+1)/2$ valid query--key pairs for independent segments of
length $s_i$. Matrix training work uses forward, weight-gradient and
input-gradient contractions where applicable. Vision attention uses its
bidirectional windows and the vocabulary head uses supervised positions.
Rematerialization and optimizer arithmetic belong to executed-work
estimates, whose coverage is stated separately.

Numerical trajectories use a separate 10-update run for each arm. The
comparison checks all-rank input identity, learning-rate identity, finite
loss and gradient norms, and the predeclared scalar tolerances. The
comparison covers 80 rank-updates per arm on eight dies and 160 on sixteen
dies. We retain module-level output and gradient checks where an operator
replacement changes arithmetic order.

\subsection{Same-workload implementation changes}

\begin{figure*}[!t]
  \centering
  \includegraphics[width=\textwidth]{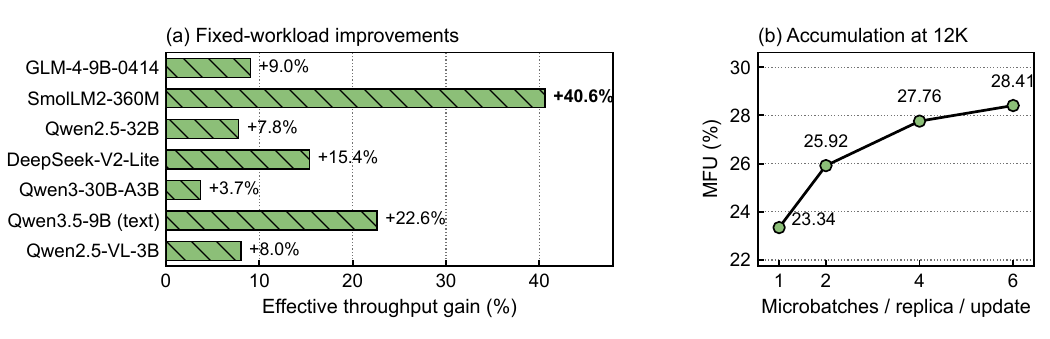}
  \caption{Training gains under the HyperInfraRSI workload contract.
    (a) Each implementation improved effective tokens/s/die over its
    matched reference, by 3.7--40.6\% across seven comparisons. Bars use
    $(\text{optimized}/\text{reference}-1)$ from
    Table~\ref{tab:fixed-pairs}. (b) Increasing the number of accumulated
    microbatches on DeepSeek-V2-Lite at 12K changes the global batch.
    MFU here measures how utilization varies with capacity.}
  \Description{The left panel is a horizontal bar chart of seven relative
    throughput gains from 3.7 to 40.6 percent. The right panel is a line of
    MFU against one, two, four and six microbatches per replica per update for
    DeepSeek-V2-Lite, rising from 23.34 to 28.41 percent.}
  \label{fig:s4-pairs}
\end{figure*}

\begin{table*}[!t]
  \centering
  \small
  \caption{Fixed-workload pairs measured over unprofiled updates 9--30.
    A separate 10-update scalar trajectory gate passes for each pair.
    Length is sequence length for text and packing budget for the VLM.
    VLM throughput counts supervised tokens. GBS denotes global batch size.}
  \label{tab:fixed-pairs}
  \begin{tabular}{llrllrr}
    \toprule
    Model & Length / GBS & Dies & Intervention & MFU (\%) &
      Tokens/s/die before & Tokens/s/die after \\
    \midrule
    GLM-4-9B-0414 & 8192 / 8 & 8 & Selective checkpointing &
      $24.67 \rightarrow 26.90$ & 1,434.12 & 1,563.72 \\
    SmolLM2-360M & 9216 / 24 & 8 & Implicit causal SDPA &
      $15.32 \rightarrow 21.55$ & 13,978.33 & 19,655.95 \\
    Qwen2.5-32B & 8192 / 16 & 16 & Implicit causal SDPA &
      $28.26 \rightarrow 30.47$ & 479.66 & 517.09 \\
    DeepSeek-V2-Lite & 12288 / 8 & 8 & Implicit causal SDPA &
      $20.23 \rightarrow 23.34$ & 3,606.12 & 4,160.94 \\
    Qwen3-30B-A3B & 16384 / 16 & 8 & Implicit causal SDPA &
      $27.02 \rightarrow 28.02$ & 2,538.15 & 2,632.38 \\
    Qwen3.5-9B (text) & 12288 / 16 & 8 & RMSNorm + native GDN &
      $29.71 \rightarrow 36.44$ & 2,086.91 & 2,559.11 \\
    Qwen2.5-VL-3B & 7168 / 8 & 8 & Background prefetch &
      $23.29 \rightarrow 25.17$ & 875.91 & 946.29 \\
    \bottomrule
  \end{tabular}
\end{table*}

Table~\ref{tab:fixed-pairs} pairs each implementation with its own
reference on homogeneous hardware. Each pair has a ten-update numerical
check and separate 30-update timing runs. On eight-die GLM-4-9B,
selective checkpointing saved 0.473~s per update while increasing peak
allocation from 30.53 to 41.46~GiB. That is 43~ms saved per additional
GiB, a quantity the planner can compare with the memory available on the
training layout.

Four rows test the causal attention candidate marked \textbf{A} in
Figure~\ref{fig:architecture}. Implicit causal scaled dot-product attention
(SDPA) lets the backend enforce causality without materializing the mask.
At fixed work the four throughput gains range from 3.7\% to 40.6\%
(Figure~\ref{fig:s4-pairs}(a)). The largest gain occurred on SmolLM2 at
9K, where the change also released 4.52~GiB. Both arms use the same
geometry, which exceeds the released checkpoint's 8K positional limit.
A separate run at its released 8K limit delivered 19,734 tokens/s/die.
The reusable procedure checks mask and segment semantics, forward and
backward dispatch, and local numerical agreement at the intended shape.

\subsection{Following a bottleneck across successive changes}
\label{sec:successive-changes}

\begin{figure}[t]
  \centering
  \includegraphics[width=\columnwidth]{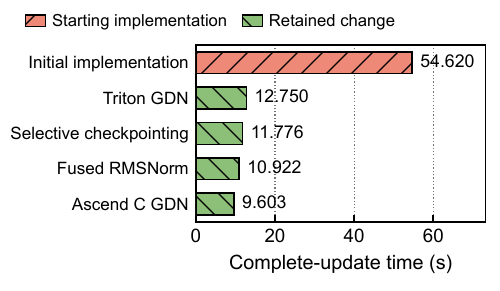}
  \caption{HyperInfraRSI training comparisons for Qwen3.5-9B at 12K and
    GBS16 on eight dies. Each bar keeps the preceding changes and measures
    unprofiled updates 9--30 in its own 30-update run. Mean complete-update
    time falls from 54.620 to 9.603~s. The 11.776~s configuration is the
    reference for the combined RMSNorm and GDN trial in
    Table~\ref{tab:fixed-pairs}.}
  \Description{Five horizontal bars of complete-update time. The initial
    implementation is 54.620 seconds, Triton GDN is 12.750, selective
    checkpointing is 11.776, fused RMSNorm is 10.922, and the Ascend C GDN
    kernel is 9.603.}
  \label{fig:qwen35-trajectory}
\end{figure}

We used HyperInfraRSI to separate two decisions on the Qwen3.5-9B text
backbone, which mixes softmax attention and gated delta-rule (GDN) blocks.
Should the trainer switch GDN backends, and should it change which
activations it recomputes? For the first comparison, the trial kept
whole-layer recomputation, 12K context, GBS16 and eight dies fixed.
The released and Triton GDN implementations passed a ten-update comparison
covering 80 rank-updates per arm. Complete-update time fell from 54.620
to 12.750~s. Keeping Triton in place then isolated the checkpointing
change, which reduced the update to 11.776~s
(Figure~\ref{fig:qwen35-trajectory}).

That 11.776~s configuration became the reference for the next decision.
Fusing RMSNorm while preserving the trainable offset and FP32 conversion
order brought the update to 10.922~s. A single-die probe at the training
shape compared the Triton and Ascend~C GDN backends against the same
numerical checks. Forward plus backward took 39.53 and 16.45~ms,
respectively. We then tested the Ascend~C kernel in the complete trainer.
The combined RMSNorm and GDN change passed the ten-update check across
80 rank-updates per arm and two microbatches per update. Its maximum
absolute loss and gradient-norm differences from the reference were
\(1.15\times10^{-5}\) and \(2.07\times10^{-3}\). Unprofiled updates took
9.603~s, giving 22.63\% higher effective throughput than the
11.776~s reference (Table~\ref{tab:fixed-pairs}).

\begin{figure*}[!t]
  \centering
  \includegraphics[width=\textwidth]{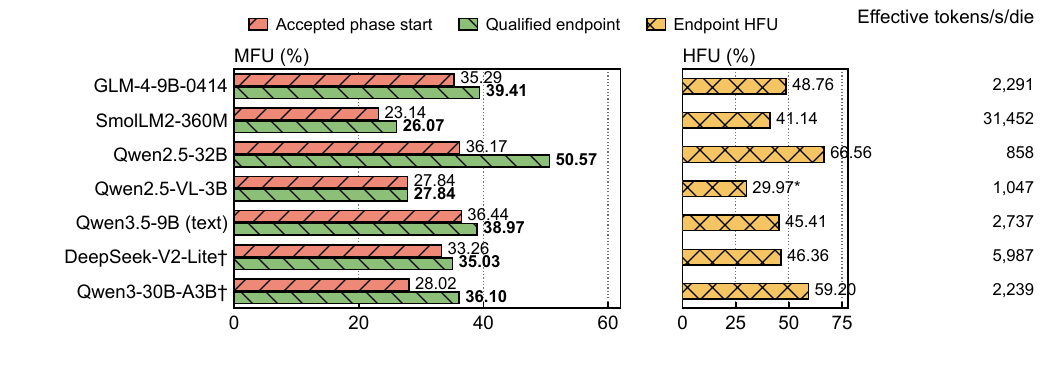}
  \caption{Seven-model operating points. The MFU bars show each model's
    accepted phase start and qualified endpoint. The VLM kept its starting
    configuration. Other endpoints can change batch size or sequence length.
    HFU uses device counters over a separate window. The right column reports
    effective tokens/s/die over the same unprofiled updates 9--30 used for
    MFU. Daggers mark MoE models and the asterisk marks a separate VLM
    timing run at the same recipe. Table~\ref{tab:workload-manifest} gives
    the exact workloads.}
  \Description{Seven model rows. Each row carries two horizontal MFU bars, one
    for the accepted phase start and one for the qualified endpoint, a
    separate HFU bar,
    and the effective token rate as a number.}
  \label{fig:operating-points}
\end{figure*}

Across the five fixed-work configurations, MFU rose from 6.41\% to
36.44\%, a $5.69\times$ throughput gain. The endpoint delivered 2,559
effective tokens/s/die at 55.99~GiB peak allocation. The 38.97\% endpoint in
Figure~\ref{fig:operating-points} uses a larger global batch and belongs
to a separate capacity comparison.

\subsection{Diagnosing an input stall in multimodal training}
\label{sec:vlm-performance}

For Qwen2.5-VL-3B, we used HyperInfraRSI to decide where to look beyond
device kernels. Timing the input iterator showed a median wait of
313~ms for the next packed batch. The vision-language entry point
bypassed the shared prefetcher even though the configuration enabled it.
We connected the loader to that prefetcher and compared the on and off
settings in the same training source. Both arms used the same
supervised-row vocabulary projection because a separate dense-to-selected
projection check exceeded the ten-update tolerance
(Appendix~\ref{app:vlm-sequence}).

The diagnostic showed that the median wait fell below 1~ms. The
performance decision used independent, unprofiled timings. Supervised
throughput rose from 875.91 to 946.29 tokens/s/die, an 8.04\% gain,
with matching losses and gradient norms across 80 rank-updates per arm
(Table~\ref{tab:fixed-pairs}). With prefetch enabled, the next trace
showed 140~ms of median host time spent constructing position indices.
This observation prompted a different candidate, caching templates by
modality sequence and image grid. We compared the cached positions with
direct construction and kept prefetch enabled in both arms. Across two
paired comparisons, caching increased throughput by 9.23--12.34\% and
brought MFU to 27.49--27.84\%.

\begin{figure*}[!t]
  \centering
  \includegraphics[width=\textwidth]{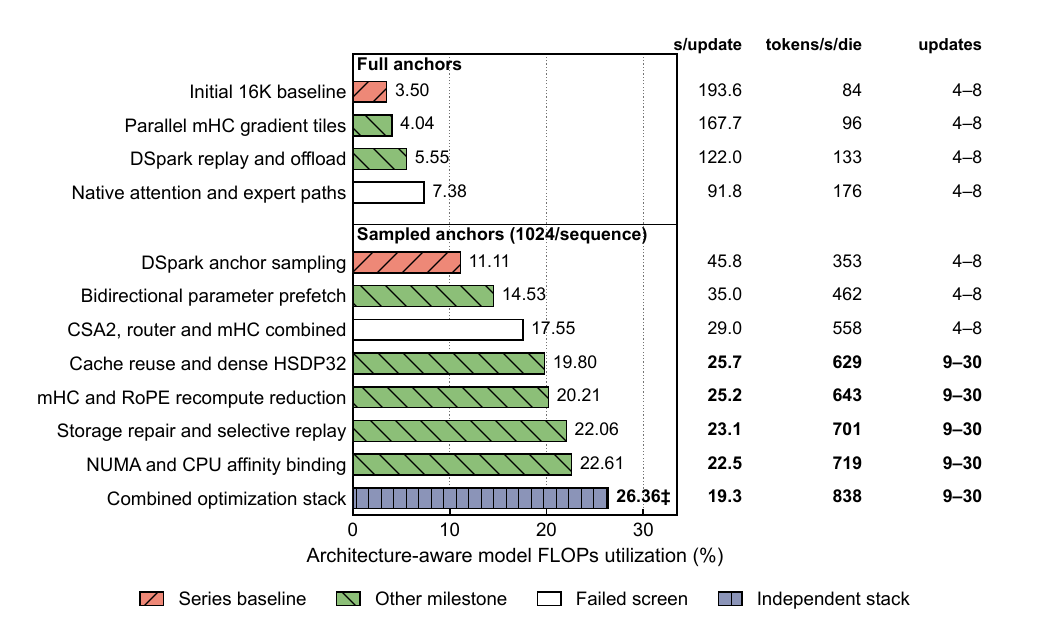}
  \caption{DeepSeek V4.1 Flash optimization on 256 dies. Each bar is a
    measured milestone. Full and sampled anchors define separate workloads.
    For the eight sampled-anchor milestones, MFU times mean update time
    equals 508.82 at the reported precision. Update time falls from 45.793
    to 19.304~s and MFU rises from 11.11\% to 26.36\%. The right columns
    give mean update time, effective token rate and timing window. The
    $2.37\times$ span uses different windows at its endpoints
    (sensitivity 2.34--$2.40\times$). At the final milestone ($\ddagger$),
    an independently developed combined stack averaged 19.301--19.308~s
    in three 30-update runs, a 0.03\% spread. Hollow bars mark failed scalar checks. Vertical hatching identifies the
    independently developed endpoint.}
  \Description{A horizontal bar chart of twelve archived milestones in two
    separated groups. Bars grow from 3.50 percent at the initial full-anchor
    baseline to 7.38 percent, restart at 11.11 percent for the sampled-anchor
    workload and rise to 22.61 percent in the plotted affinity-tuned run, then to
    26.36 percent for the independently developed stack. Hollow bars at
    7.38 and 17.55 percent mark failed screens. Three numeric columns to the right of each bar give mean update time,
    effective token rate, and the update range the mean covers, which is updates
    4 to 8 for the screened milestones and 9 to 30 for the qualified ones.}
  \label{fig:dsv41-climb}
\end{figure*}

\subsection{Amortizing update cost}

\begin{table}[t]
  \centering
  \small
  \caption{DeepSeek-V2-Lite capacity sweep at 12K, one sample per local
    microbatch, eight dies, and learned routing. All rows use the
    implicit-causal implementation.}
  \label{tab:capacity}
  \begin{tabular}{rrrr}
    \toprule
    GBS & Microbatches & MFU (\%) & Tokens/s/die \\
    \midrule
     8 & 1 & 23.34 & 4,160.94 \\
    16 & 2 & 25.92 & 4,619.28 \\
    32 & 4 & 27.76 & 4,948.32 \\
    48 & 6 & 28.41 & 5,063.68 \\
    \bottomrule
  \end{tabular}
\end{table}

The capacity series in Table~\ref{tab:capacity} varies the number of
microbatches per update with sequence length, local microbatch size,
parallel layout, optimizer, and routing fixed. Let $m$ be that count.
We fit $T(m)=a+bm$ from two completed short unprofiled runs at $m=1$ and
$m=2$. The measured intercept and slope are 0.550~s and 2.335~s per
microbatch. Independent short-window measurements at $m=4$ and $m=6$
are within 0.42\% of their time predictions. A separate 30-update run
at $m=6$ measures 14.560~s per step, 28.41\% MFU, and 5,064 tokens/s/die.
The peak allocated memory is 50.16~GiB at both
$m=4$ and $m=6$. Numerical comparisons at global batches 32 and 48
cover all constituent microbatches within each update.

Increasing the global batch amortizes update-level costs across more
microbatches. HyperInfraRSI uses this sweep to select a batch that fits
the memory budget. An implementation trial at that batch then has its
own fixed-workload reference.

\subsection{Qualified operating points}
\label{sec:operating-points}

Figure~\ref{fig:operating-points} compares the validated reference at the
start of the high-utilization campaign with the highest qualified MFU for
each model. Each endpoint passes its numerical gate at its own workload
shape and has a separate 30-update, unprofiled confirmation. Global batch,
sequence length, and die count can change between endpoints.
Table~\ref{tab:workload-manifest} records both configurations for each model.

Qwen2.5-32B reaches 50.57\% MFU and 858.17 tokens/s/die at 8K and GBS64.
The recipe retains attention outputs and uses native RoPE and RMSNorm
with a fused SwiGLU path. DeepSeek-V2-Lite reaches 35.03\% at 14K and
GBS320 with a chunked native vocabulary loss. Qwen3-30B-A3B reaches 36.10\%
at 32K and GBS32 with attention activation retention and native Q/K
normalization. Its effective token throughput changes from 2,632.38 at
16K to 2,239.31 tokens/s/die at 32K. The longer context increases useful
attention work per token, so MFU and token throughput measure different
aspects of that transition. Fixed-workload speedups use the paired
evidence in Table~\ref{tab:fixed-pairs}.

\begin{table*}[t]
  \centering
  \small
  \caption{Stock and endpoint timings at matched work. Both runs use the
    same model, sequence length or packing budget, global batch and die
    count. The start uses the stock SDPA recipe. Means use the last 20
    updates when available and omit the first update of shorter runs.
    Timed updates are reported per arm (stock/end if they differ).
    Dashes mark workloads without an architecture-aware FLOP audit.
    Daggers denote MoE models.}
  \label{tab:fixed-work-spans}
  \begin{tabular}{llrrrrrr}
    \toprule
    & & Timed & \multicolumn{2}{c}{Mean update (s)} & \multicolumn{2}{c}{MFU (\%)} & \\
    \cmidrule(lr){4-5}\cmidrule(lr){6-7}
    Model & Length / GBS / dies & updates & Stock & End & Stock & End & Ratio \\
    \midrule
    Qwen3.5-9B & 12K / 16 / 8 & 20 & 54.598 & 9.603 & 6.41 & 36.44 & $5.69\times$ \\
    Qwen2.5-VL-3B & 8,192 budget / 8 / 8 & 13 & 6.261 & 2.395 & \multicolumn{2}{c}{---} & $2.61\times$ \\
    Qwen3-30B-A3B$^\dagger$ & 8K / 16 / 8 & 13 & 13.497 & 5.487 & \multicolumn{2}{c}{---} & $2.46\times$ \\
    GLM-4-9B-0414 & 8K / 8 / 8 & 13 & 5.748 & 4.815 & 24.52 & 29.27 & $1.19\times$ \\
    Qwen2.5-32B & 8K / 16 / 16 & 20 & 17.077 & 15.842 & 28.27 & 30.47 & $1.08\times$ \\
    \bottomrule
  \end{tabular}
\end{table*}

The starting points in Figure~\ref{fig:operating-points} already include
accepted optimizations. Table~\ref{tab:fixed-work-spans} compares the
stock recipe with a later implementation at the same workload. For each model it reports the largest eligible
observed timing span, from the slowest stock SDPA run to the fastest
changed configuration in the same measurement class. Each pair matches
the token count and sum of squared segment lengths at every logged
update. Five of the seven models had an eligible faster pair. SmolLM2
and DeepSeek-V2-Lite had no such stock pair outside validation mode.

The table distinguishes the three short-screen estimates from the two
long-run spans. For example, the $2.61\times$ VLM span uses a packing
budget of 8,192 and 13 timed updates per arm. The isolated 8.04\% prefetch
gain in Table~\ref{tab:fixed-pairs} uses a 7,168-token budget, its own
numerical check and independent 30-update runs.

\begin{figure*}[!t]
  \centering
  \includegraphics[width=\textwidth]{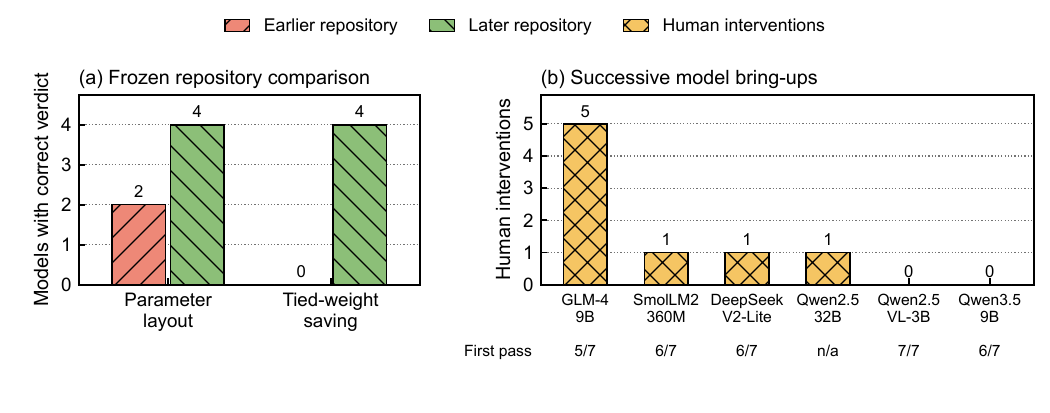}
  \caption{Repository experience on model bring-up. (a) The same four
    models were tested with two frozen repository versions. Correct layout
    verdicts rose from 2 to 4 after fixes for SmolLM2's tied aliases and
    DeepSeek-V2-Lite's packed experts. Adding the tied-weight save check
    raised correct verdicts from 0 to 4. For SmolLM2, flagging the shared
    embedding weights was the expected verdict. (b) Bars count human interventions across
    six successive bring-ups on different models. The row below gives
    first-pass checks out of seven. Qwen2.5-32B has no aggregate first-pass
    score. The last model, Qwen3.5-9B, was held out.}
  \Description{Grouped bars show earlier and later correct verdicts out of
    four models: 2 and 4 for parameter layout, 0 and 4 for tied-weight saving.
    The six chronological intervention counts are 5, 1, 1, 1, 0 and 0.
    The corresponding first-pass counts are 5/7, 6/7, 6/7, unreported,
    7/7 and 6/7.}
  \label{fig:bringup}
\end{figure*}

\subsection{A 25\% MFU target on two supernodes}
\label{sec:archival}

Could an already-tuned 763B DeepSeek V4.1 Flash model reach the
campaign's recorded target of 25\% MFU? The model ran across two
supernodes, using 256 accelerator dies in 32 compute nodes. At 16K
context, global batch 256 and 1,024 auxiliary prediction anchors per
sequence, the target allows 20.35~s per optimizer update. The question
was where to recover time while preserving that training workload.

We applied HyperInfraRSI to the archived runs to select the comparison
workload, estimate recoverable time and check the final gain
(Figures~\ref{fig:contract} and~\ref{fig:dsv41-climb}). The full-anchor
recipe started at 3.50\% MFU over updates 4--8. The last of three
subsequent milestones reached 7.38\% in screening but failed its scalar correctness
check. Sampling 1,024 DSpark anchors per sequence changed the auxiliary
objective, establishing a new 16K, GBS256 reference on 256 dies at
11.11\%. Bidirectional parameter prefetch brought the screened update
from 45.793 to 35.025~s. A later configuration narrowed the domain of
parameter all-gathers and reused the cache, completing 30 updates and
an independent repeat. Removing duplicate mHC and rotary-position work
then reduced update time from 25.702 to 25.174~s. A sparse-attention
and routing screen reached 17.55\% MFU but failed its scalar check.
Figure~\ref{fig:dsv41-climb} shows both this result and the 7.38\% screen
as diagnostic observations. Neither supplied a reference for a gain.

After the storage repair and CPU affinity tuning, the update took
22.509~s. HyperInfraRSI compared the remaining 2.16~s with exposed
communication and uncovered time on each of four profiled ranks
(Figure~\ref{fig:deficit}). The measured interval, 1.72--2.75~s, spanned the 2.16~s deficit. On the rank at 1.72~s, recovering
the whole interval would still leave 0.44~s to find.

The final combined stack was developed independently. We used
HyperInfraRSI to compare it with the immediately preceding
affinity-tuned configuration at the same 1,024 anchors and over the same
updates 9--30. The paired update times were 22.499 and 19.304~s.
MFU rose from 22.62\% to 26.36\%, crossing the target with 16.55\% higher
supervised throughput per die. The roughly 3.20~s saved exceeded the
exposed communication and uncovered time on each sampled rank.
The three independent 30-update runs each supplied 7,680 rank-update
records with finite loss and gradient norms. These records support the
timing and finiteness of the combined run. The comparison measures the
stack as a whole.

The longer $2.37\times$ span starts with a short screen over updates
4--8. In 22 runs at the same sequence length and global batch, the
largest observed difference between the two timing windows was 1.18\%.
Applying that difference to the screened starting point gives a
sensitivity range of 2.34--$2.40\times$. The GBS512 and GBS1024 capacity
experiments have different workloads and use separate references.

\subsection{Repository experience on model bring-up}
\label{sec:repository}

Performance tuning needs a valid starting implementation. If a loader breaks
weight tying, a faster training run would measure a different model. To test
what HyperInfraRSI can carry forward, we held a bring-up validation suite
fixed and changed only the version of the procedures and checks. The suite runs
two checks on four released models that between them cover tied embeddings, a
dense baseline, per-expert MoE weights and a large dense model: whether the
built model's parameter layout matches the release, and whether parameters a
checkpoint must save once are detected as tied. Each cell carries the verdict a
correct checker must give, including a failure where SmolLM2 does tie its
embeddings.

With the model checkpoints and expected verdicts fixed, changing the
HyperInfraRSI repository raised correct decisions from 2 of 8 to 8 of 8
(Figure~\ref{fig:bringup}(a)). Two gains repaired an existing check.
The layout comparison learned to recognize SmolLM2's tied parameter
aliases and DeepSeek-V2-Lite's packed expert weights. The other four
gains extended coverage. After a save-path repair, the repository gained
a check for shared weights at checkpoint save time. Applied to all four
models, it correctly flagged SmolLM2's tied embeddings and cleared the
other three. The measured outcome is the verdict of the versioned
checking code on each model.

We replayed the tied-weight defect on one Ascend die using the released
SmolLM2-360M checkpoint. We ran the original and repaired loaders twice
each, reversing their order on the second pass. Both original runs stopped
before the first update when the output head and token embedding lost
their shared storage. With the repair, all 290 parameters, both buffers,
and the BF16 logits for a 64-token input matched the Hugging Face reference
bit for bit in both runs. Each then completed three 256-token training
updates with matching losses and finite gradient norms. This replay
isolates the change that restored the shared weights.

An eight-die comparison also measured the cost of loading the released
weights. In two repetitions the repaired native loader used 0.095~GiB
of peak allocated HBM during initialization, compared with 0.676~GiB
for the application loader. Loading and checking the tensors took
2.28--2.53~s through the native loader and 1.03--1.05~s through the
application loader. Both reached 11.57~GiB during training.

Across six bring-ups in order, ending with the held-out Qwen3.5-9B family, human
decision interventions fell from five to none, and first-pass gate counts rose
from 5 of 7 to 7 of 7 before the held-out model passed 6 of 7
(Figure~\ref{fig:bringup}(b)). The models differ and the operator grew
familiar with the workflow, so this is a trend rather than a controlled effect.

\subsection{What the search costs}
\label{sec:search-cost}

Table~\ref{tab:campaign-cost} accounts for the cost of obtaining each
validated configuration. On the 256-die campaign, 445 recorded jobs used
10,835.3 die-hours. Job records for 11 of the 13 archived milestones
accounted for 794.3 die-hours. The 155 failed jobs used 2,690.8 die-hours
(24.8\% of the total). Counting the benchmarks, numerical comparisons,
rejections and confirmations keeps the cost of the search visible.
Occupied time merges concurrent jobs. The seven-model campaign averaged
2.60 concurrent jobs, compared with 1.06 for the 256-die campaign.

\begin{table}[htb]
  \centering
  \small
  \caption{Cost of the recorded campaigns. Occupied time merges concurrent
    jobs and excludes idle stretches; concurrency is job over occupied time.}
  \label{tab:campaign-cost}
  \begin{tabular}{lrrrrr}
    \toprule
    Campaign & Jobs & Job & Occup. & Conc. & Die-h \\
    & & (h) & (h) & & \\
    \midrule
    V4.1 Flash (256 dies) & 445 & 46.20 & 43.51 & 1.06 & 10,835.3 \\
    Seven models (2--16) & 486 & 32.53 & 12.50 & 2.60 & 254.4 \\
    \midrule
    Combined & 931 & 78.73 & 56.01 & 1.41 & 11,089.7 \\
    \bottomrule
  \end{tabular}
\end{table}

\section{Discussion and evidence scope}
\label{sec:discussion}

\paragraph{Interpreting a performance gain.}
The prefetch experiment isolates the effect of one switch at a fixed
workload. The Qwen3.5-9B trajectory measures successive configurations
that retain earlier changes, and the archived DeepSeek comparison measures
a combined stack. At 256 dies, HyperInfraRSI quantifies how much time the
profiled intervals could recover and checks the later implementation against
the preceding configuration. The timed trials establish the gain for that
combination. To reuse parameter prefetch on another workload, the
planner needs that workload's exposed all-gather time and the memory
available to hold weights early.

\paragraph{Hardware and accounting.}
The seven-model comparisons measure changes within HyperParallel on one
accelerator family. They use the declared BF16 peak and the useful-work
model in Section~\ref{sec:utilization}. The recorded token counts, model
FLOPs and update times let readers reconstruct each rate. Reusing a
result on a different accelerator or at another precision requires the
corresponding peak and a timing run at the same workload.

\paragraph{Numerical and repository scope.}
Short trajectories detect problems in the active training path, but
convergence, downstream quality, and rare long-run numerical faults require
training-length validation under their own workload and repeated seeds.
The frozen-version comparison isolates improvements in executable checks
on four models (Section~\ref{sec:repository}). The six chronological
bring-ups span different models and a progressively more experienced
operator, both of which can affect the intervention count.

\section{Related work}
\label{sec:related}

\paragraph{Distributed execution and diagnosis.}
ZeRO and PyTorch FSDP reduce replicated training state and provide
practical sharding~\cite{zero,fsdp}. Activation checkpointing can trade
memory for replay, and work on selective recomputation shows how that
tradeoff changes at training scale~\cite{recomputation}. These mechanisms
provide choices for the optimization workflow. Alpa searches
operator and stage parallelism in a compiler stack using model and
cluster information~\cite{alpa}. dPRO connects distributed traces
and critical-path diagnosis to optimization strategies~\cite{dpro}.
HyperInfraRSI uses corresponding execution and diagnostic concepts
to prioritize measured experiments around an existing, mutable training
framework. Its comparison unit includes model work, reported correctness,
and complete training update time.

\paragraph{Kernel optimization and experimental agents.}
FlashAttention illustrates the benefits of eliminating traffic with an
IO-aware exact attention algorithm~\cite{flashattention}. KernelBench
studies language-model-generated implementations with correctness and
kernel-speed criteria~\cite{kernelbench}. KernelBrain combines
profiling feedback and staged resource allocation in GPU kernel
search~\cite{kernelbrain}. MLAgentBench provides tasks and tool-use
protocols for ML experimentation~\cite{mlagentbench}. Our evaluation
uses budgeted experimental planning for distributed training. Related
kernel-level checks serve as local tests within an end-to-end optimization
task.

What separates this work from the closest of those systems is the unit of
acceptance. A kernel-level agent accepts a candidate on its own correctness
and speed, which leaves open whether the complete update improved; we accept a
change only on a complete-update window under a frozen workload contract, and
that contract is what keeps an implementation gain separable from a workload
change. The second difference is that experience is versioned and therefore
measurable: Section~\ref{sec:repository} holds a validation suite fixed and
varies only the repository version.

\section{Conclusion}

HyperInfraRSI gives a planning agent a way to test performance hypotheses
in a running distributed trainer. A trace identifies time that a change
could recover. HyperParallel runs the candidate, and the trial controller
uses numerical checks and independent timings to decide whether to keep
the implementation. On Qwen2.5-VL-3B,
this sequence linked an input stall to an 8.04\% throughput gain and then
identified position construction as the next source of host overhead.

Building on successive implementations at fixed work brought Qwen3.5-9B
from 6.41\% to 36.44\% MFU on eight dies. At 256 dies, the workload and
timing controls isolate a 16.55\% gain in supervised throughput for the
independently developed DeepSeek V4.1 Flash configuration over its immediate reference.
The portable result is a procedure with explicit preconditions and checks.
For example, a later model can test implicit causal attention at its own
sequence geometry and measure the resulting change in training throughput.

\section{Artifact and reproducibility}
\label{sec:artifact}

The artifact links each reported configuration to its model and data,
training source, numerical checks, runtime path and unprofiled timing
window. Independent scripts reconstruct MFU and effective throughput
from the rank and update records. The archived 256-die series also
records the windows for its short screens and its independent long runs.

The analysis can be replayed on CPU. For a device reproduction, start
from the recorded checkpoint, input and parallel layout. Check that the
candidate executes the intended path and passes the numerical comparison,
then collect independent unprofiled timings. Appendix~\ref{app:manifest}
gives the seven workload configurations and the accounting conventions.
Appendix~\ref{app:vlm-sequence} gives the controls for the multimodal
prefetch and position-cache experiments.

\bibliographystyle{ACM-Reference-Format}
\bibliography{references}

\appendix
\section{Measurement manifest}
\label{app:manifest}

Table~\ref{tab:workload-manifest} lists the phase-start and accepted
configurations for the seven model workloads. A packing budget for a
multimodal workload is an upper bound on the local representations
created by the data loader. The geometry audit uses the observed
segments and image grids for each update. Full-model trainable paths
include the vision encoder and merger for the VLM case. The Qwen3.5
experiment uses its text backbone.

\begin{table*}[t]
  \centering
  \small
  \caption{Measurement manifest for the qualified operating points. Each
    recipe lists context or packing budget, GBS, and die count. MFU and
    effective throughput cover updates 9--30. Throughput counts supervised
    tokens for the VLM. Device HFU covers updates 9--10 for text and
    9--14 for the VLM.}
  \label{tab:workload-manifest}
  \begin{tabular}{lllrrrr}
    \toprule
    Model & Start recipe & Endpoint recipe & Start MFU (\%) & End MFU (\%) & HFU (\%) & Tokens/s/die \\
    \midrule
    GLM-4-9B-0414 & 8,192 / 64 / 8 & 8,192 / 128 / 8 & 35.29 & 39.41 & 48.76 & 2,290.76 \\
    SmolLM2-360M & 8,192 / 24 / 2 & 4,096 / 36 / 1 & 23.14 & 26.07 & 41.14 & 31,452.15 \\
    Qwen2.5-32B & 8,192 / 32 / 16 & 8,192 / 64 / 16 & 36.17 & 50.57 & 66.56 & 858.17 \\
    Qwen2.5-VL-3B & 7,168 / 8 / 8 & 7,168 / 8 / 8 & 27.84 & 27.84 & 29.97 & 1,046.81 \\
    Qwen3.5-9B text & 12,288 / 16 / 8 & 12,288 / 64 / 8 & 36.44 & 38.97 & 45.41 & 2,736.70 \\
    DeepSeek-V2-Lite & 12,288 / 64 / 8 & 14,336 / 320 / 8 & 33.26 & 35.03 & 46.36 & 5,987.29 \\
    Qwen3-30B-A3B & 16,384 / 16 / 8 & 32,768 / 32 / 8 & 28.02 & 36.10 & 59.20 & 2,239.31 \\
    \bottomrule
  \end{tabular}
\end{table*}

\subsection{Analytical replay}

Each window records elapsed time, effective tokens, workload geometry,
and peak for the participating dies. The replay verifies update and
rank coverage. It checks equal useful component FLOPs for paired
updates and local microbatch geometry for a capacity series. Allocation
receipts and profiler captures state their coverage separately.

The counter runs synchronize each rank at the capture boundaries and
use calibrated Cube and Vector floating-point events on every
participating die. Events include covered device replay and optimizer
kernels. Host, AI CPU and unclassified arithmetic are outside this
scope. Dividing by matched unprofiled time yields the HFU column
in Table~\ref{tab:workload-manifest}. The VLM template's six-update
counter window has 26.20\% MFU.

The Kimi and DeepSeek audits aggregate model work and time over
their original windows. Capacity sweeps record each geometry separately.

\subsection{Launching a device reproduction}

Recreate the released weights and tokenizer indicated by the
workload manifest, the recorded backend and package versions, and
the complete input corpus. Configure the given data, expert or
context parallel groups as applicable. Inspect the exact commands
and the logical model state before training. For parallel execution,
record the full participating world size rather than the device count
of the process's local host. Verify that all declared launchers
complete and that the observed model arithmetic matches the
independent calculation with the same denominator.

Use separate launches for diagnostic profiles and unprofiled
performance. Retain the warmup and collection schedules, selected
ranks and trace start and stop steps. Collect full-step times
over the preregistered window even when some updates are slower.
For a reproduced change, check the active operator path and its
numerical gate on the same source and inputs. Profile data can
attribute costs after this control and support a new candidate.

\subsection{Replaying the repository comparison}

Run the same bring-up validation suite at the two frozen repository
versions in Figure~\ref{fig:bringup}(a). For each released model,
compare the checker verdict for parameter layout and for saving tied
weights with the expected outcome. Count a cell as correct when these
agree. Flagging shared embeddings is the expected outcome for SmolLM2.
All eight cells can be replayed on CPU.

The one-die loader test in Section~\ref{sec:repository} starts from
the same released SmolLM2 checkpoint each time. Compare the two loaders
in both orders. Check sharing between the token embedding and output
head, then compare the loaded tensors and the 64-token logits before
starting three training updates. For the separate eight-die loading
comparison, use the same released weights and input tokens, 8K sequences,
global batch eight and a matched runtime. Reverse the two HP loaders'
order in the second repetition. Record initialization peak HBM and loading
time separately from the training peak.

\paragraph{Accounting for accelerator use.}
The development ledger records 254.38 die-hours across 486 host
launches with valid admission and exit clocks; the 445 supernode jobs
of the 256-die case add 10,835.3 die-hours. Fifty-three admissions lack
a usable terminal clock. Planner time, standalone probes and offline
profiler export are outside both totals.

\section{Multimodal input-pipeline controls}
\label{app:vlm-sequence}

The Qwen2.5-VL-3B input-pipeline trials fix the 7,168-token packing
budget, global batch eight, eight accelerator dies and the vision
encoder. The metric counts supervised output tokens. The same input
can contain many more text and image positions than supervised targets.

\paragraph{Fixing the projection path.}
Both arms project the hidden rows that have valid shifted labels. A
separate dense-to-selected check used identical text, pixels, geometry
and labels. Across 80 rank-updates, the full head projected 571,297
input rows and the selected head projected 130,021 supervised rows.
Three isolated BF16 probes matched the logits, but the dense and selected
paths exceeded the numerical tolerance over ten complete updates.
Consequently the measured prefetch and cache gains both use selected
projection on each side of the comparison.

\paragraph{Testing prefetch and position caching.}
Use a phase trace to time the iterator wait, then toggle prefetch in the
same training source and time unprofiled updates 9--30
(Table~\ref{tab:fixed-pairs}). For the cache experiment, compare the
template positions against direct construction for the same modality
sequence and image grid. The paired runs matched inputs, losses and
gradient norms across 80 rank-updates per arm. The observed throughput
gains were 9.23--12.34\% in two repetitions. The faster run processed
1,047 supervised tokens/s/die, or 4,582 input tokens/s/die when all
positions were counted.

\end{document}